\RequirePackage[OT1]{fontenc}
\documentclass[conference]{IEEEtran}
\ifdefined\pdfglyphtounicode
  \InputIfFileExists{glyphtounicode-cmex.tex}{}{}
\fi
\usepackage{cite}
\usepackage{amsmath,amssymb,amsfonts}
\usepackage{graphicx}
\usepackage{textcomp}
\usepackage{xcolor}
\usepackage{array}
\usepackage{url}
\graphicspath{{figures/}}
\makeatletter
\newcommand{\setfloattype}[1]{\def\@captype{#1}}
\newcommand{\linebreakand}{%
  \end{@IEEEauthorhalign}\hfill\mbox{}\par
  \vspace{1em}\mbox{}\hfill\begin{@IEEEauthorhalign}}
\makeatother
\newcommand{\authorname}[1]{\IEEEauthorblockN{\makebox[0.30\textwidth][c]{#1}}}
\newcolumntype{L}[1]{>{\raggedright\arraybackslash}p{#1}}
\def\BibTeX{{\rm B\kern-.05em{\sc i\kern-.025em b}\kern-.08em
T\kern-.1667em\lower.7ex\hbox{E}\kern-.125emX}}

\begin{document}
\title{Repeated Contact with Peripheral News Domains:\\
Semantic Diversity and Persistent Interest Formation}

\author{
\authorname{1\textsuperscript{st} Shun Hamaguchi}
\IEEEauthorblockA{\textit{The University of Tokyo}\\Tokyo, Japan\\hamaguchi@torilab.net}
\and
\authorname{2\textsuperscript{nd} Masaki Chujyo}
\IEEEauthorblockA{\textit{The University of Tokyo}\\Tokyo, Japan\\mchujyo@g.ecc.u-tokyo.ac.jp}
\and
\authorname{3\textsuperscript{rd} Tetsuya Nozawa}
\IEEEauthorblockA{\textit{The Asahi Shimbun Company}\\Tokyo, Japan\\nozawa-t1@asahi.com}
\linebreakand
\authorname{4\textsuperscript{th} Ryoma Komiyama}
\IEEEauthorblockA{\textit{The Asahi Shimbun Company}\\Tokyo, Japan\\komiyama-r@asahi.com}
\and
\authorname{5\textsuperscript{th} Shintaro Kimura}
\IEEEauthorblockA{\textit{The Asahi Shimbun Company}\\Tokyo, Japan\\kimura-s6@asahi.com}
\and
\authorname{6\textsuperscript{th} Fujio Toriumi}
\IEEEauthorblockA{\textit{The University of Tokyo}\\Tokyo, Japan\\tori@sys.t.u-tokyo.ac.jp}
}
\maketitle

\begin{abstract}
Understanding diversity in news consumption requires attention to both the breadth of content and the persistence of contact with particular domains. We distinguish core domains, which consistently occupy central positions in a user's reading history, from peripheral domains, and examine associations between peripheral reading patterns, subsequent semantic diversity, and the formation of new core domains. We analyze Asahi Shimbun Digital browsing logs from April 2024 to March 2025 for 23,674 users who read at least ten distinct articles in each month. The observation window is divided into three consecutive four-month periods. Articles are grouped into semantic clusters, and core domains are identified from their persistent positions in monthly reading rankings. We measure semantic diversity using GSscore, and characterize peripheral reading using turnover and revisit rate. We compare 1,200 pairs of users matched on initial reading characteristics: a repeated-contact group with low turnover and high revisit rate in the middle period, and a transient-exploration group with the opposite pattern. The repeated-contact group exhibits a significantly smaller mean increase in GSscore from the first to the final period, indicating a smaller decline in semantic diversity. A larger proportion of this group also retains all middle-period core domains while adding domains that were not core domains in either earlier period. These findings are consistent with an association between repeated peripheral reading and both the relative maintenance of semantic diversity and the expansion of users' sets of core domains.
\end{abstract}

\section{Introduction}
Advances in information technology have made information readily accessible, while raising concerns that people may encounter a restricted range of content without being aware of this narrowing~\cite{pariser}. In news consumption, sustained attention to a limited set of domains may reduce opportunities to encounter information outside those domains. Such concerns motivate discussion of informational health and the conditions under which users maintain access to a broad information environment~\cite{toriumi}.

News, in particular, is a major source of information through which people learn about events in society and form opinions. Biased information consumption may distort people's perceptions of social conditions and limit their exposure to diverse perspectives, with potential consequences for public opinion formation~\cite{pariser}. Against this background, researchers have sought to measure diversity using browsing histories to understand what information news readers encounter. These studies evaluate the diversity of individual users' reading through measures such as the semantic breadth of the articles they read~\cite{sasaki,takiguchi,sonoda2022,sonoda2024}.

However, aggregating diversity as the breadth of content read over a period does not capture the temporal characteristics of the contact that constitutes this breadth. Two users may encounter the same domains and exhibit similar overall diversity, yet one may switch rapidly between domains while the other repeatedly returns to a few; these patterns differ in the continuity of contact. News reading also encompasses both contact with core domains that reflect persistent interests and contact with other domains. From this perspective, users whose reading is highly diverse may still have core domains that they read consistently. Even users with the same core domains may differ in their overall reading patterns depending on how they allocate reading to other domains and how consistently they return to them. Thus, diversity in reading content may vary not only with the strength of interest in core domains, but also through a process in which users repeatedly encounter peripheral domains while retaining their core domains, with some peripheral domains subsequently becoming new core domains. We examine this possibility using the temporal structure of browsing logs.

We use the term \emph{semantic cluster} for a group of articles with similar semantic content. A \emph{core domain} is a semantic cluster that repeatedly appears among a user's most frequently read clusters across multiple months; \emph{peripheral domains} are those outside the user's core set. This distinction provides a behavioral basis for describing persistent centers of reading while allowing peripheral contact to vary in continuity. In particular, a domain's peripheral status does not by itself imply that contact with it is isolated or short-lived.

This study examines how the temporal characteristics of peripheral reading are associated with subsequent changes in semantic diversity and the formation of new core domains. We analyze 12 months of browsing logs from Asahi Shimbun Digital, dividing the observation window into three consecutive four-month periods. Semantic diversity refers here to the semantic breadth of the articles users read. Our analysis concerns observed reading choices and the persistence of their distribution across domains.

The analysis proceeds in three stages. We first describe the prevalence and persistence of core domains. We then compare observed reading with null models that retain core articles while randomizing peripheral articles, examining selectivity beyond core domains. Finally, we characterize peripheral reading in the middle period using turnover and revisit rate, and compare subsequent outcomes between two groups with contrasting peripheral reading patterns---a transient-exploration group and a repeated-contact group---after matching users on their initial reading characteristics. The outcomes are changes in semantic diversity and the addition of new core domains, including additions that preserve existing core domains.

The study makes two contributions. First, it jointly describes the persistence of core reading and selectivity within peripheral reading using a year of behavioral logs. Second, it relates differences in the turnover and repetition of peripheral contact to subsequent semantic diversity and expansion of the set of core domains through comparisons of users with similar observed initial characteristics. These comparisons identify associations between reading patterns and later outcomes at the user level; they do not establish a causal effect of repeated contact.

\section{Related Work}
\subsection{Measuring News Diversity and Its Temporal Structure}
News diversity has been evaluated through the number of topics encountered, the distribution of attention across topics, and the semantic breadth of consumed articles. Sasaki et al.\ used browsing logs from a news application to measure users' reading diversity with GSscore, which is based on similarities between article vectors and their centroid, and examined its relationship with subsequent continued use and reading activity~\cite{sasaki}. Takiguchi et al.\ combined Sentence-BERT article representations with GSscore to investigate relationships between diversity in news reading histories and characteristics of the content consumed~\cite{takiguchi}. These approaches capture semantic variation beyond the categories assigned to articles.

Another approach uses distances between articles. Sonoda et al.\ evaluated content diversity in news application logs using average pairwise distance (APD) between article-title vectors~\cite{sonoda2022}. In subsequent log analyses and user experiments, they separately evaluated the diversity of recommended articles and the diversity of articles that users actually clicked, using APD for both~\cite{sonoda2024}. The breadth of available recommendations and the breadth of users' realized choices are distinct quantities. The present study concerns the latter: which articles users select and how they return to particular domains. Accordingly, we analyze the semantic diversity of consumed articles rather than recommendation candidates or displayed content.

Measures that aggregate articles into a set or distribution over a period cannot, by themselves, distinguish the ordering or spacing of contact. Even for the same set of articles, reading them within a short interval differs from reading them across repeated visits. Loecherbach et al.\ examined news selection sequences underlying aggregate diversity, investigating relationships between topic choices in different time windows and subsequent choices~\cite{loecherbach}. Makhortykh et al.\ likewise used newspaper website click logs to analyze transitions between topics within browsing sessions~\cite{makhortykh}. These studies highlight the value of examining the sequence of choices alongside aggregate content diversity.

Prior work has also examined changes in diversity over time. Sonoda et al.\ analyzed weekly content diversity in relation to user activity~\cite{sonoda2022}. Using approximately one year of browsing histories, Kiddle et al.\ examined diversity at weekly and monthly resolutions with a measure combining category composition and semantic differences between articles~\cite{kiddle}. Our contribution builds on this temporal perspective by distinguishing persistent core domains from peripheral domains and describing how contact with the latter is organized. We use GSscore to characterize the semantic diversity of article collections, turnover to describe changes in monthly peripheral reading distributions, and revisit rate to capture repeated contact with the same semantic domains. We then relate these reading patterns to subsequent changes in overall semantic diversity.

\subsection{Long- and Short-Term Interests in News Reading}
News recommendation research has developed approaches that represent users' interests at different time scales. An et al.\ proposed a recommendation model that combines long-term user representations with short-term representations derived from recent reading histories~\cite{an}. Their distinction between persistent preferences and recently expressed interests is relevant to the present study because a reading history can contain patterns with different degrees of temporal stability.

The duration of an interest and the centrality of a domain in a user's reading are, however, distinct dimensions. A domain can be encountered repeatedly without becoming one of the user's most frequently read domains. Moreover, whether a domain qualifies as central depends on its position relative to other domains within the observation period. Our core domains are therefore defined directly from persistent positions in monthly reading rankings, rather than from latent user representations learned by a recommendation model. Domains outside the user's core set are treated as peripheral.

This operational distinction does not classify all peripheral reading as transient. Instead, it allows us to characterize the continuity of peripheral contact separately from the persistence of core domains. We examine whether core domains remain present across periods and whether users subsequently acquire additional core domains that were absent from their earlier core sets. The distinction links the observed structure of reading histories to changes in which domains become persistently central.

\subsection{Changing Interest Domains and Repeated Contact}
Research on evolving news interests provides evidence of both change and stability. Liu et al.\ compared users' monthly topic distributions using Google News click logs~\cite{liu}. On average, the difference between the most recent month and a previous month increased with temporal distance, indicating the importance of accounting for changes in news interests. Epure et al.\ analyzed temporal changes in relationships between news categories and found that these relationships varied over time while also exhibiting stable periods lasting several months~\cite{epure}. Together, these studies motivate the joint consideration of persistence and variation in news reading.

At a shorter time scale, Veloso et al.\ represented online newspaper browsing sessions as sequences of topics and used a stochastic model to examine relationships between previous reading and the next topic selected~\cite{veloso}. This perspective addresses the ordering of topic choices within sessions, whereas changes across months concern a longer time scale. Repeated contact with peripheral domains over days or weeks provides another way to characterize reading patterns in relation to subsequent persistent interests.

We connect these perspectives by relating users' peripheral reading patterns to their subsequent semantic diversity and acquisition of new core domains. Repeated contact here means returning to articles within the same semantic domain; it does not require reopening the same article. We characterize the continuity of peripheral contact at the user level and compare subsequent outcomes between users with different reading patterns. This complements the study of within-session sequences and long-term topic distributions by bringing core persistence, peripheral repetition, and semantic diversity into a common analysis. It also distinguishes the amount of peripheral reading from the temporal organization of that reading.

\section{Data and Methods}
\subsection{Data and Study Population}
We use browsing logs from April 1, 2024, to March 31, 2025, from Asahi Shimbun Digital, the online news service of The Asahi Shimbun Company, one of Japan's major news organizations. The cohort comprises 23,674 users who read at least ten distinct articles assigned to semantic clusters in each month. We divide the observation window into three consecutive four-month periods: PRE (April--July 2024), MID (August--November 2024), and POST (December 2024--March 2025). The logs record article views. Referrer information was unavailable, so we could not determine how readers reached individual articles.

PRE provides baseline reading characteristics for matching, MID defines peripheral reading patterns, and POST provides subsequent outcomes. We group users by MID turnover and revisit rate, compare their PRE-to-POST changes in semantic diversity, and examine POST core domains relative to the PRE and MID core sets to assess new core formation and retention.

\subsection{Semantic Clusters and Core Domains}
We define a semantic cluster as a group of articles with semantically similar titles. To provide a common basis for comparisons across PRE, MID, and POST, we cluster titles from the entire observation window jointly. To reduce the influence of formulaic series names on clustering, we exclude titles containing specific terms used in such recurring series. Titles containing Latin letters in the ASCII range (\mbox{A--Z} or \mbox{a--z}) are also excluded. Each unique title is treated as one input, without weighting by its number of views, so that frequently read titles do not disproportionately influence clustering.

We apply OpenAI's \textnormal{text-embedding-3-small} model to article titles to obtain semantic vectors. We L2-normalize the vectors, reduce their dimensionality to 256 using principal component analysis (PCA), and L2-normalize them again. Let $\mathbf z_i$ denote the resulting vector for title $i$. We fit a Gaussian mixture model with 30 components:
\begin{equation}
p(\mathbf z_i)=\sum_{k=1}^{30}\pi_k\,\mathcal N(\mathbf z_i\mid\boldsymbol\mu_k,\boldsymbol\Sigma_k),
\label{eq:gmm}
\end{equation}
where $\mathcal N(\mathbf z_i\mid\boldsymbol\mu_k,\boldsymbol\Sigma_k)$ is the multivariate normal probability density with mean vector $\boldsymbol\mu_k$ and covariance matrix $\boldsymbol\Sigma_k$. The mixing weights satisfy $\pi_k\geq0$ and $\sum_{k=1}^{30}\pi_k=1$. We use diagonal covariance matrices and assign each title to the cluster with the highest posterior membership probability. We chose 30 clusters because this level of detail was suitable for distinguishing the topics covered by the newspaper articles.

Let $n^{\mathrm{Top3}}_{u,c,t}$ be the number of months in period $t$ in which cluster $c$ ranks among user $u$'s three most frequently read clusters, by article count. The user's core set is
\begin{equation}
C_{u,t}=\left\{c\mid n^{\mathrm{Top3}}_{u,c,t}\geq3\right\}.
\label{eq:core}
\end{equation}
Thus, a core domain ranks in the monthly top three in at least three of the four months. In figures and tables, we abbreviate ``core domain'' as ``core.'' We call $|C_{u,t}|$ the \emph{core count} (the number of core clusters), and articles read within these domains \emph{core articles}. If $s_{u,c,t}$ is the share of the user's reading allocated to cluster $c$ in period $t$, the total core-domain share is
\begin{equation}
S^{\mathrm{Core}}_{u,t}=\sum_{c\in C_{u,t}}s_{u,c,t}.
\label{eq:share}
\end{equation}
Semantic clusters represented in the user's reading but outside $C_{u,t}$ are \emph{peripheral domains}; articles read within these domains are \emph{peripheral articles}.

\subsection{Semantic Diversity}
We measure the semantic diversity of consumed articles using GSscore~\cite{sasaki,takiguchi}. For user $u$ and period $t$, let $J_{u,t}$ be the number of articles read, indexed by $j=1,\ldots,J_{u,t}$. Let $\mathbf a_j$ denote the L2-normalized, 256-dimensional vector of article $j$ after PCA, obtained from its title as described in Section~III-B. GSscore is thus computed from the post-PCA vectors. The centroid and GSscore are
\begin{equation}
\boldsymbol\mu_{u,t}=\frac{1}{J_{u,t}}\sum_{j=1}^{J_{u,t}}\mathbf a_j,
\label{eq:centroid}
\end{equation}
\begin{equation}
\mathrm{GS}_{u,t}=\frac{1}{J_{u,t}}\sum_{j=1}^{J_{u,t}}\frac{\mathbf a_j\cdot\boldsymbol\mu_{u,t}}{\|\mathbf a_j\|\|\boldsymbol\mu_{u,t}\|}.
\label{eq:gs}
\end{equation}
GSscore is the mean cosine similarity between the articles and their centroid. Higher values indicate greater semantic homogeneity and therefore lower semantic diversity. Lower values indicate higher diversity. We define change from PRE to POST as
\begin{equation}
\Delta\mathrm{GS}_u=\mathrm{GS}_{u,\mathrm{POST}}-\mathrm{GS}_{u,\mathrm{PRE}}.
\label{eq:delta}
\end{equation}
Positive values indicate decreasing semantic diversity; negative values indicate increasing diversity.

\begin{figure}[!t]
{\setfloattype{figure}
\centering
\includegraphics[width=\columnwidth]{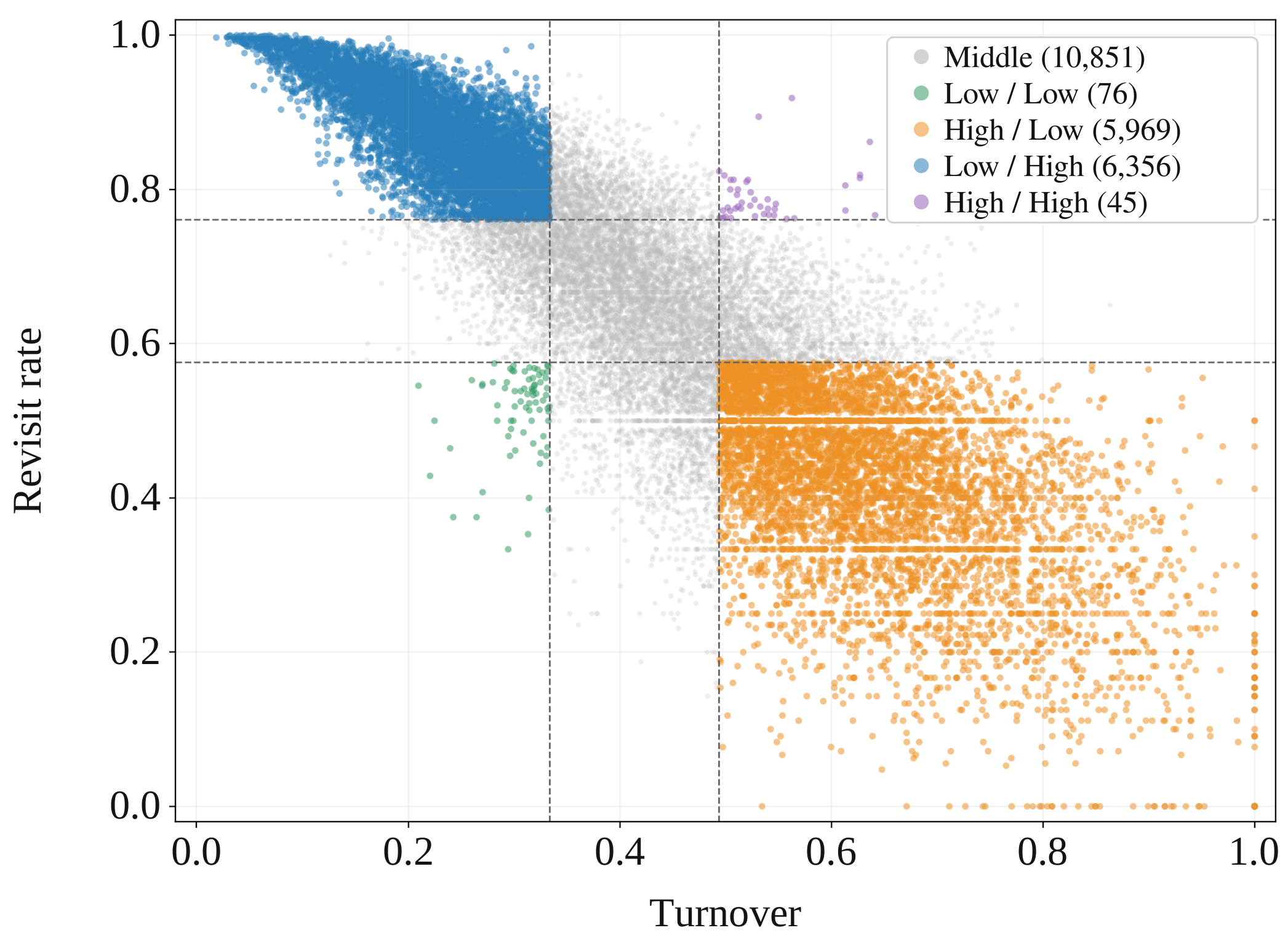}
\caption{MID turnover and revisit rate. Dashed lines mark the lower and upper terciles. Legend labels give turnover/revisit categories, in that order; High and Low denote the upper and lower thirds. Middle comprises the remaining plotted users. Numbers are user counts.}
\label{fig:groups}
}
\end{figure}

\subsection{Peripheral Reading Behavior}
\subsubsection{Turnover}
We quantify month-to-month changes in peripheral reading using Jensen--Shannon divergence (JSD)~\cite{lin}. For user $u$ and MID month $m$, let $\mathbf p_{u,m}$ be the distribution of peripheral reading over the 30 clusters. Its $k$th element, $p_{u,m,k}$, is the proportion of that month's peripheral article views allocated to cluster $k$.

For two distributions $\mathbf p$ and $\mathbf q$, with $\mathbf h=(\mathbf p+\mathbf q)/2$, JSD is
\begin{equation}
\mathrm{JSD}(\mathbf p,\mathbf q)=\frac{1}{2}D_{\mathrm{KL}}(\mathbf p\|\mathbf h)+\frac{1}{2}D_{\mathrm{KL}}(\mathbf q\|\mathbf h),
\label{eq:jsd}
\end{equation}
where
\begin{equation}
D_{\mathrm{KL}}(\mathbf p\|\mathbf h)=\sum_{k:p_k>0}p_k\log_2\left(\frac{p_k}{h_k}\right).
\label{eq:kl}
\end{equation}
Terms with zero probability contribute zero. JSD lies between zero and one: it is zero for identical distributions and one when their positive-probability supports do not overlap.

For the four MID months $m_1,\ldots,m_4$ in chronological order, turnover is the average JSD over the three adjacent month pairs:
\begin{equation}
T_u=\frac{1}{3}\sum_{j=1}^{3}\mathrm{JSD}(\mathbf p_{u,m_j},\mathbf p_{u,m_{j+1}}).
\label{eq:turnover}
\end{equation}
Low turnover indicates a stable monthly allocation across peripheral clusters; high turnover indicates larger changes in the peripheral domains visited or the reading shares allocated to them. Fig.~\ref{fig:groups} shows the MID distributions of turnover and revisit rate.

\subsubsection{Revisit Rate}
Revisit rate measures the proportion of peripheral contacts preceded by recent contact with the same cluster. We count contacts at the user--cluster--day level: reading multiple articles from the same cluster on one day constitutes one contact.

\begin{figure}[!t]
{\setfloattype{figure}
\centering
\includegraphics[width=\columnwidth]{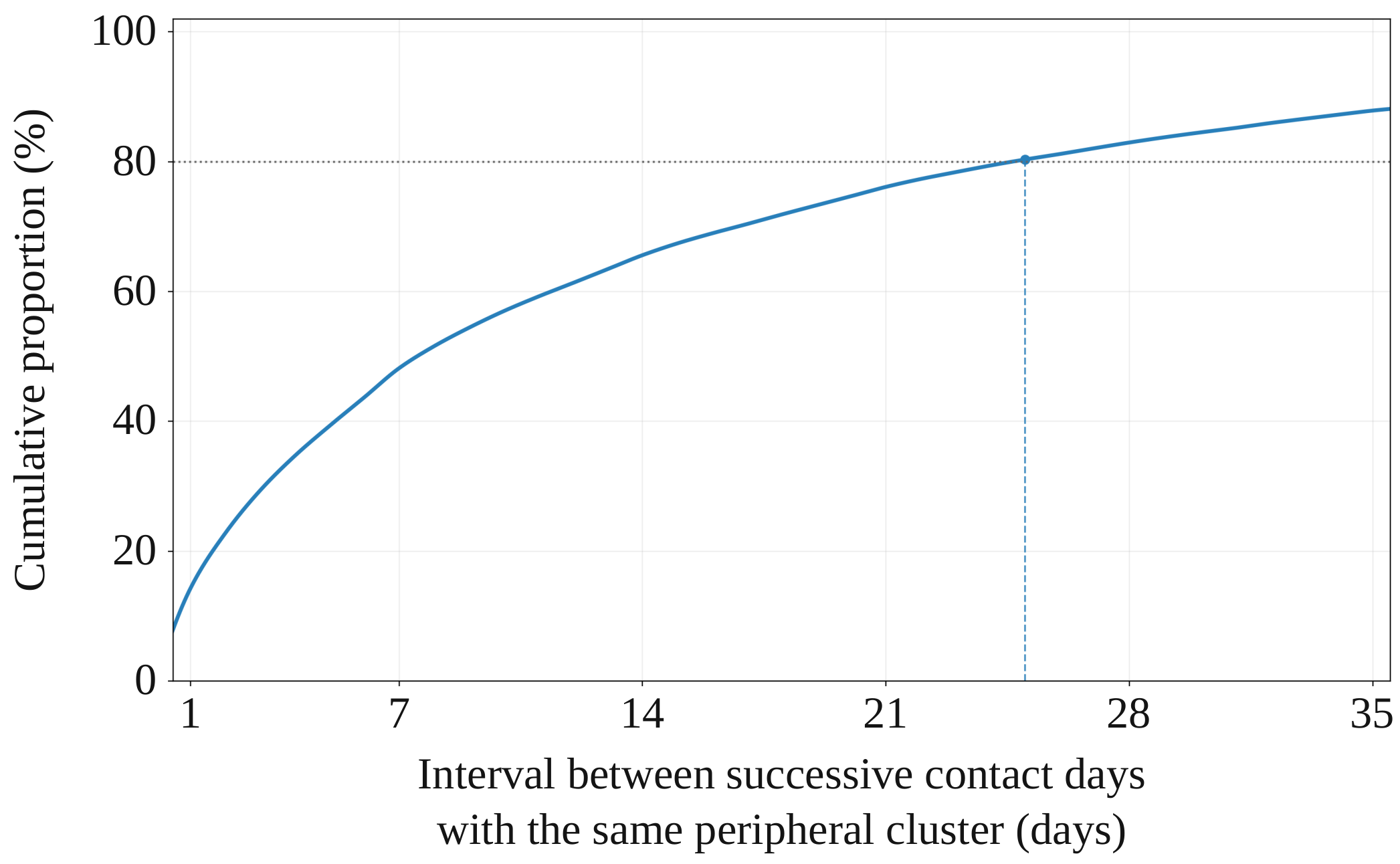}
\caption{User-averaged cumulative distribution of intervals between successive contact days with the same peripheral cluster. The 80th-percentile threshold is 25 days.}
\label{fig:intervals}
}
\par\vspace{12pt}
{\setfloattype{table}
\caption{Null-model comparison conditions and questions examined}
\label{tab:null}
\centering\footnotesize
\begin{tabular}{@{}L{0.23\columnwidth}L{0.72\columnwidth}@{}}
\hline
Comparison & Question examined\\\hline
Observed vs.\ Null 1 & Is peripheral article selection more concentrated than random selection?\\
Observed vs.\ Null 2 & With cluster selection held as observed, is article selection more concentrated than random selection?\\\hline
\end{tabular}
\par
}
\end{figure}

To select the revisit window, we calculate intervals between successive contact days with the same peripheral cluster. Fig.~\ref{fig:intervals} shows the average of users' individual cumulative interval distributions (equal weight per user), computed over users for whom such intervals are observed. The smallest interval at which the cumulative proportion reaches 80\% is 25 days. We therefore classify a contact as a revisit if the user contacted the same cluster between one and 25 days earlier.

Let $N^{\mathrm{contact}}_u$ be the total number of evaluated contacts and $N^{\mathrm{revisit}}_u$ the number satisfying this condition. Revisit rate is
\begin{equation}
R_u=\frac{N^{\mathrm{revisit}}_u}{N^{\mathrm{contact}}_u},\qquad N^{\mathrm{contact}}_u>0.
\label{eq:revisit}
\end{equation}
Initial contacts are included in the denominator; only qualifying revisits enter the numerator. Values range from zero to one, with higher values indicating more frequent repetition of recent peripheral contacts. A revisit can involve a different article, provided that it belongs to the same semantic cluster and meets the interval criterion.

\subsection{Comparison Design}
\subsubsection{Null Models with Core Articles Fixed}
To examine whether peripheral reading is more concentrated than random selection, and whether this concentration arises from cluster selection or article selection, we generate reference conditions for each user and period by holding observed core articles fixed and randomly replacing only peripheral articles. Candidate articles are those read by any user in the cohort in the same month of the same period, excluding articles in the focal user's core clusters. Observed peripheral articles remain eligible candidates.

Null 1 randomizes both peripheral cluster composition and the articles selected within clusters, providing a baseline without selectivity in peripheral reading. Null 2 preserves the observed number of peripheral articles for each month--cluster combination and randomly replaces only the articles within the corresponding clusters. It therefore retains observed cluster selection while randomizing article selection alone. In both models, replacement articles are selected jointly across the four-month period rather than independently by month; an article selected once cannot be selected again within the same period. We calculate GSscore for 200 draws per user, period, and model. Table~\ref{tab:null} summarizes the comparisons.

\subsubsection{Matching Between User Groups}
Contact with peripheral domains may be linked to subsequent diversity through two pathways: broadening the range of domains encountered by continually shifting between them, or deepening engagement through repeated contact with particular domains. Diversity measures that aggregate reading over a period cannot distinguish these pathways. We therefore contrast two groups at opposite ends of the spectrum of peripheral contact patterns: users who shift between peripheral domains over short intervals and users who repeatedly return to particular peripheral domains. This comparison examines which pattern is associated with the subsequent maintenance of semantic diversity and formation of new core domains.

Using the lower and upper tercile cutoffs of MID turnover and revisit rate, we define two groups (Fig.~\ref{fig:groups}). Users in the upper third of turnover \emph{and} the lower third of revisit rate constitute the high-turnover, low-revisit group ($n=5{,}969$). Users in the lower third of turnover \emph{and} the upper third of revisit rate constitute the low-turnover, high-revisit group ($n=6{,}356$). We call the former the \emph{transient-exploration group}, characterized by larger changes in peripheral domains and less repetition within the same domains. We call the latter the \emph{repeated-contact group}, characterized by smaller changes in peripheral domains and more repetition within the same domains. These groups therefore represent two joint patterns of turnover and revisit rate.

\begin{table}[!t]
{\setfloattype{table}
\caption{Core presence and persistence among 23,674 users}
\label{tab:persistence}
\centering\footnotesize
\begin{tabular}{@{}L{0.60\columnwidth}rr@{}}
\hline
Condition & Users & Proportion\\\hline
At least one core in each period & 23,369 & 98.71\%\\
At least one cluster is a core in all three periods & 22,593 & 95.43\%\\\hline
\end{tabular}
\par
}
\par\vspace{12pt}
{\setfloattype{figure}
\centering
\includegraphics[width=\columnwidth]{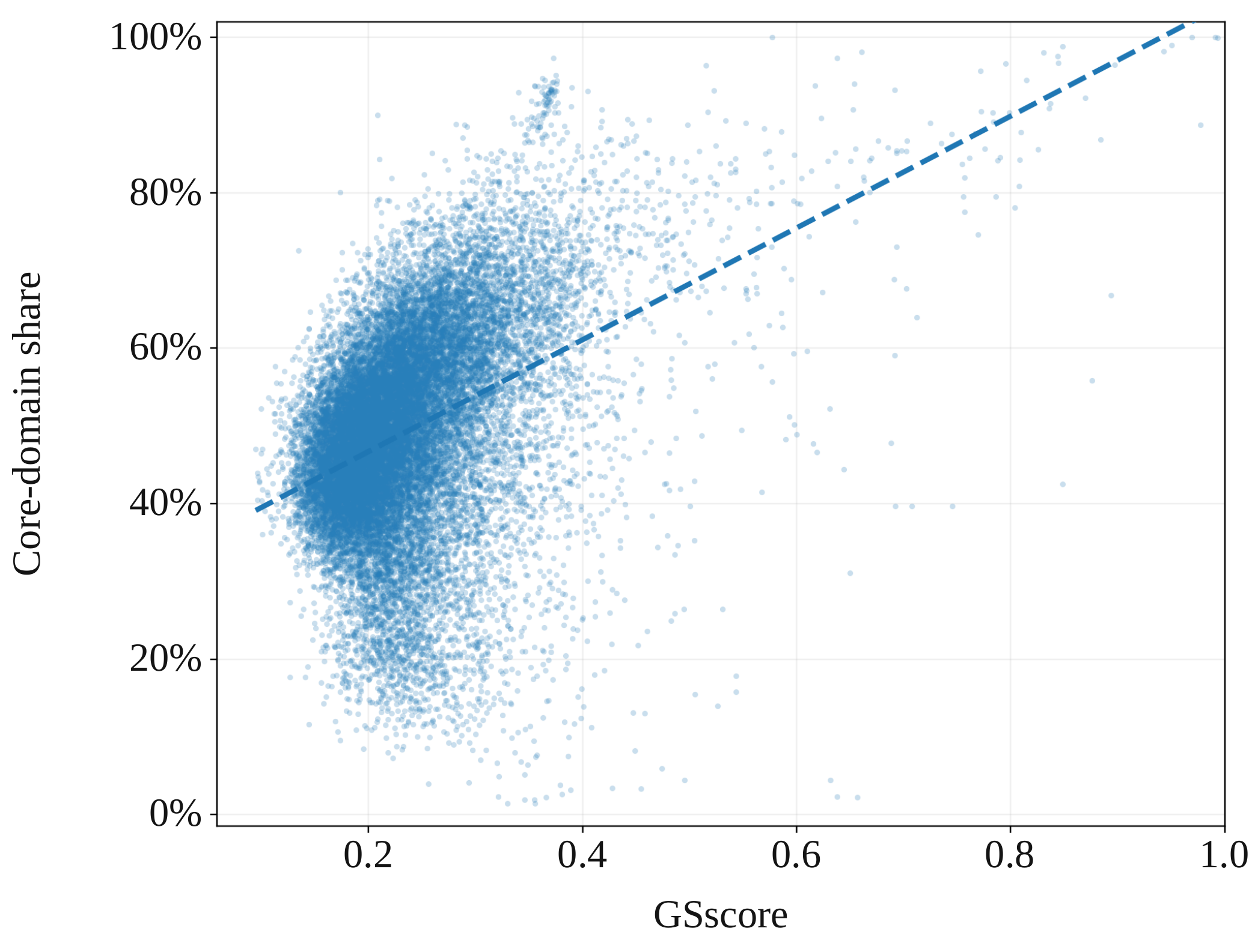}
\caption{PRE core-domain share and GSscore. The correlation is weakly positive ($r=0.1$), with substantial variation in GSscore at similar core shares.}
\label{fig:coreshare}
}
\end{table}

We match users on observed PRE characteristics: GSscore, article count, and core count. Article count is transformed as $\log(1+\text{article count})$. All covariates are standardized, and users with similar values are paired one-to-one without replacement. A pair is eligible only when its absolute difference is at most 0.1 on \emph{each} of the three standardized PRE covariates: GSscore, log-transformed article count, and core count. We assess group balance using standardized mean differences (SMDs), requiring $|\mathrm{SMD}|\leq0.1$ for every matching covariate.

\begin{figure}[!t]
{\setfloattype{figure}
\centering
\includegraphics[width=\columnwidth]{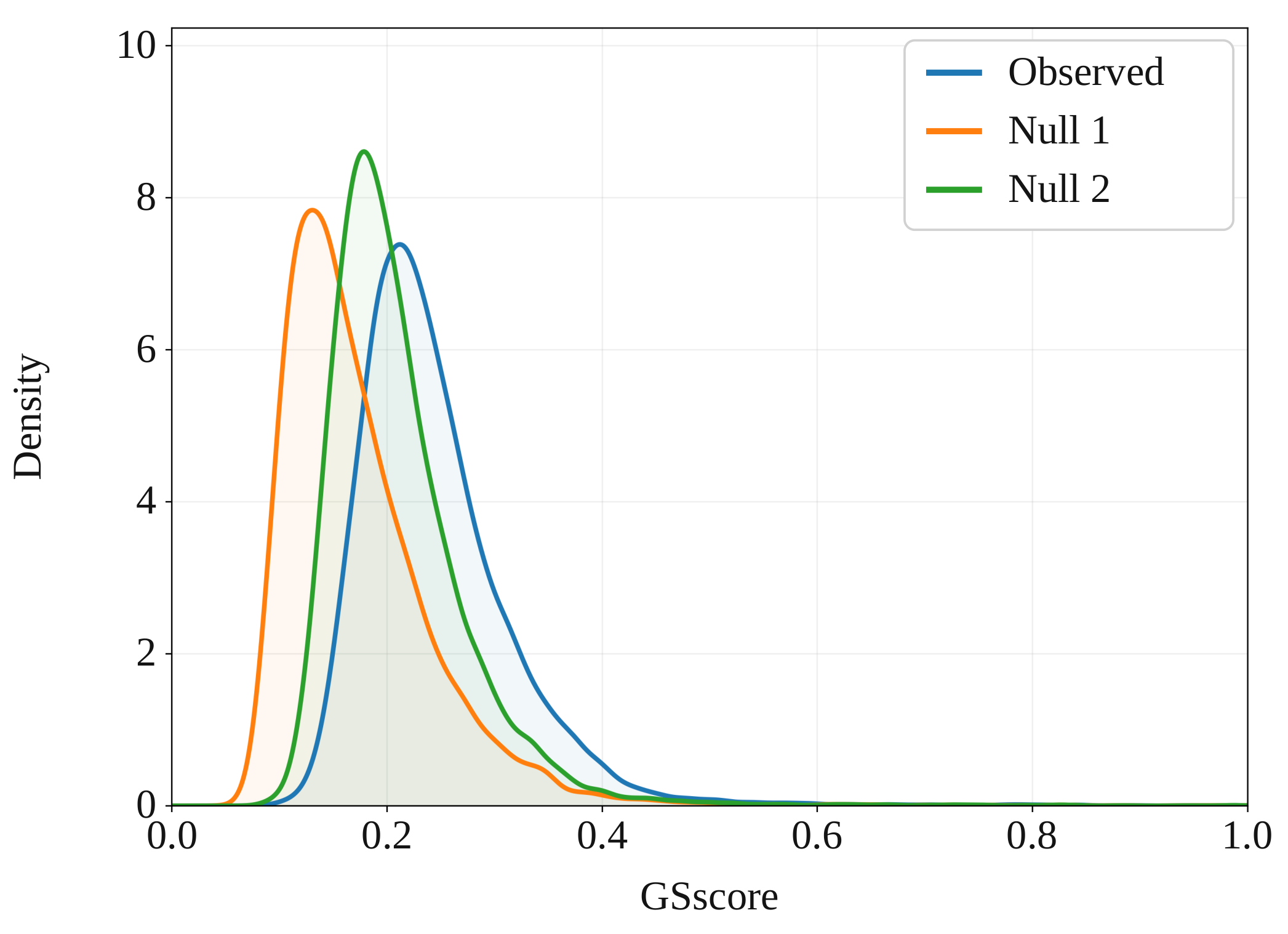}
\caption{Kernel density estimates (KDEs) of PRE GSscore for observed reading and the two null models. Both models preserve core articles; Null 2 also preserves month--cluster article counts.}
\label{fig:null}
}
\par\vspace{12pt}
{\setfloattype{table}
\caption{Matching sample and criteria}
\label{tab:matching}
\centering\footnotesize
\begin{tabular}{@{}L{0.25\columnwidth}L{0.70\columnwidth}@{}}
\hline
Item & Value or criterion\\\hline
Candidate users & 12,325 across the two groups\\
Pair eligibility & Absolute within-pair difference $\leq0.1$ for each standardized PRE covariate: GSscore, log-transformed article count, and core count\\
Matched pairs & 1,200 (2,400 users)\\
Balance criterion & $|\mathrm{SMD}|\leq0.1$ for every matching covariate\\\hline
\end{tabular}
\par
}
\par\vspace{12pt}
{\setfloattype{table}
\caption{Standardized mean differences before and after matching}
\label{tab:smd}
\centering\footnotesize
\begin{tabular}{@{}lrr@{}}
\hline
PRE covariate & Before & After\\\hline
GSscore & $-1.060$ & $-0.003$\\
Article count & $2.322$ & $0.014$\\
Core count & $0.519$ & $0.000$\\\hline
\end{tabular}
\par
}
\end{figure}

For matched pair $i=1,\ldots,M$, let $\Delta\mathrm{GS}_{i,\mathrm{contact}}$ and $\Delta\mathrm{GS}_{i,\mathrm{exploration}}$ denote the PRE-to-POST changes for the repeated-contact and transient-exploration members of pair $i$, respectively. The within-pair difference is
\begin{equation}
D_i=\Delta\mathrm{GS}_{i,\mathrm{contact}}-\Delta\mathrm{GS}_{i,\mathrm{exploration}}.
\label{eq:paired}
\end{equation}
The mean paired difference is $\overline D=M^{-1}\sum_{i=1}^M D_i$. A negative value indicates a smaller mean increase in GSscore in the repeated-contact group. We test the null hypothesis that the population mean paired difference is zero using a two-sided paired $t$-test at the 5\% significance level. The 95\% confidence interval is based on the standard error of the paired differences and a $t$ distribution with $M-1$ degrees of freedom.

\subsubsection{New Core Formation and Retention}
We distinguish newly observed POST core domains from reappearances of earlier core domains. Define
\begin{equation}
N_u=C_{u,\mathrm{POST}}\setminus\left(C_{u,\mathrm{PRE}}\cup C_{u,\mathrm{MID}}\right).
\label{eq:newcore}
\end{equation}
The set $N_u$ contains domains first observed as core domains in POST. We classify users with $N_u\neq\varnothing$ as showing \emph{expansion} if they retain all MID core domains in POST, and \emph{replacement} if at least one MID core domain is lost. Users with $N_u=\varnothing$ are classified as having \emph{no new core domains}. Reported proportions use all users in each matched group as the denominator.

\begin{figure}[!t]
{\setfloattype{figure}
\centering
\includegraphics[width=\columnwidth]{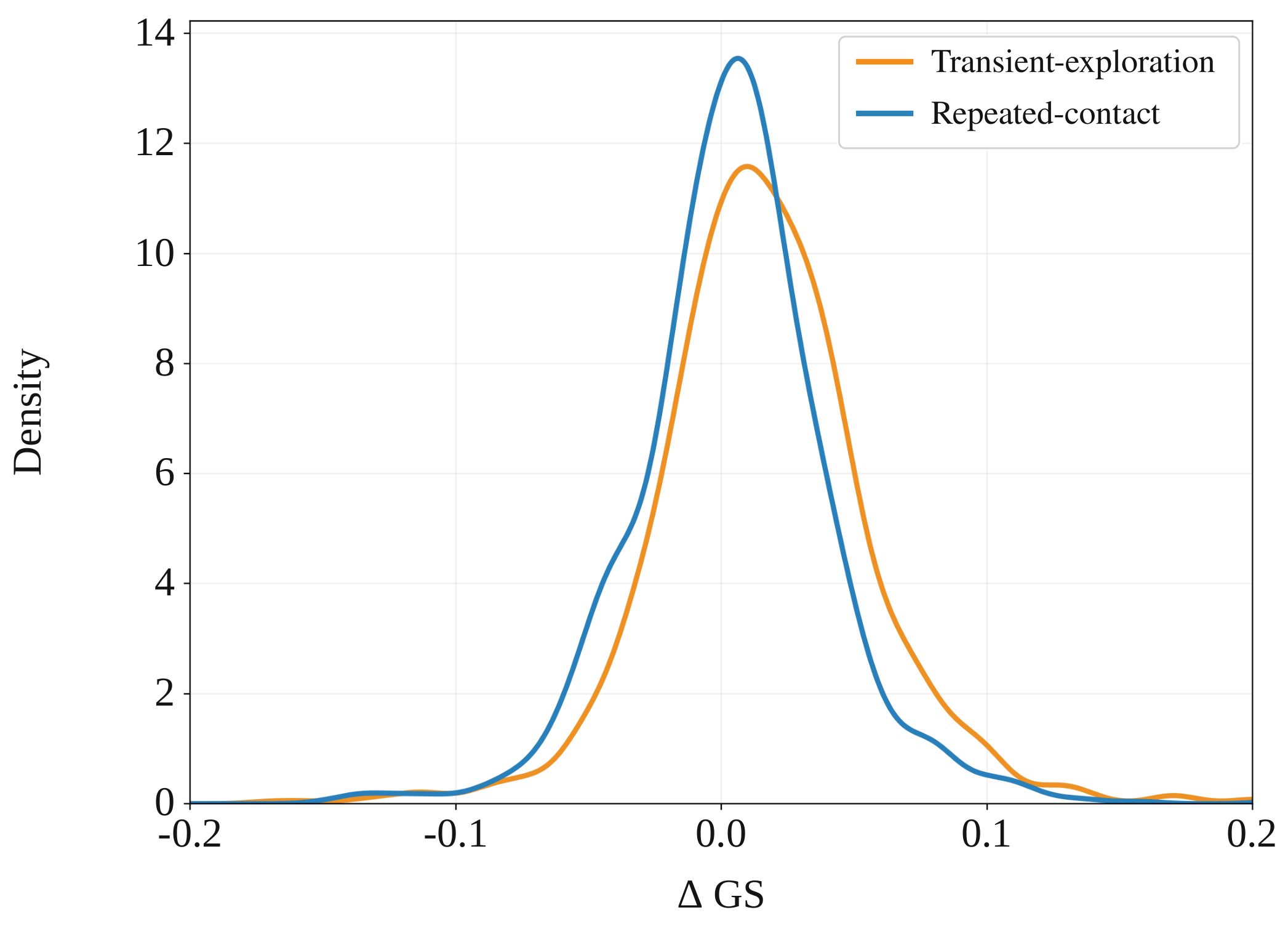}
\caption{Kernel density estimates (KDEs) of PRE-to-POST GSscore changes in the matched groups. Positive values indicate declining semantic diversity. Each group contains 1,200 users.}
\label{fig:delta}
}
\par\vspace{12pt}
{\setfloattype{table}
\caption{GSscore changes and the paired mean comparison}
\label{tab:delta}
\centering\footnotesize
\begin{tabular}{@{}lrr@{}}
\hline
Group & Mean & Median\\\hline
Transient-exploration group & 0.01616 & 0.01460\\
Repeated-contact group & 0.00449 & 0.00467\\\hline
Paired mean difference & \multicolumn{2}{r}{$-0.01167$}\\
95\% confidence interval & \multicolumn{2}{r}{$[-0.01476,-0.00858]$}\\
Two-sided $p$-value & \multicolumn{2}{r}{$2.34\times10^{-13}$}\\\hline
\end{tabular}
\par\smallskip
\parbox{\columnwidth}{Each group contains 1,200 users in 1,200 matched pairs. Changes are POST minus PRE; paired differences are repeated-contact minus transient-exploration. The test is a two-sided paired $t$-test; the confidence interval is based on paired differences. Medians are descriptive.}
\par
}
\end{figure}

\section{Results}
\subsection{Persistence of Central Reading Domains}
Table~\ref{tab:persistence} summarizes core presence and persistence in the full cohort. Of 23,674 users, 23,369 (98.71\%) have at least one core domain in each of the three periods. Furthermore, 22,593 (95.43\%) have at least one cluster that remains a core domain in all three periods. Thus, most users who read continuously throughout the year retain a persistent center of reading. The latter result concerns the persistence of at least one cluster; it does not require the entire core set to remain unchanged.

\subsection{Core Share, Diversity, and Peripheral Selection}
Fig.~\ref{fig:coreshare} plots PRE core-domain share against GSscore. Their correlation is weakly positive ($r=0.1$): a larger core share is associated with slightly greater semantic concentration. However, GSscore varies substantially among users with similar core shares. The allocation of reading to core domains therefore does not uniquely determine overall semantic diversity.

Fig.~\ref{fig:null} compares kernel density estimates of PRE GSscore for observed reading and the two null models. At the distribution level, GSscore is generally highest for observed reading, followed by Null 2 and then Null 1. Because core articles are fixed, the differences in overall GSscore arise from the peripheral articles selected: observed peripheral choices yield more semantically concentrated overall reading than random replacement. The difference from Null 2 further indicates selectivity within peripheral clusters, even after preserving month--cluster counts. Overall diversity is thus associated not only with allocation across domains but also with the articles selected within them.

\subsection{Peripheral Reading and Subsequent Diversity}
Matching yields 1,200 pairs, comprising 2,400 users (Table~\ref{tab:matching}). All three PRE covariates satisfy $|\mathrm{SMD}|\leq0.1$ after matching (Table~\ref{tab:smd}). The matched groups are therefore similar on the observed baseline variables used in the comparison.

Fig.~\ref{fig:delta} shows kernel density estimates of the PRE-to-POST changes, with the statistical comparison reported in Table~\ref{tab:delta}. Mean GSscore increases in both groups, indicating that semantic diversity declines on average. However, this increase is significantly smaller in the repeated-contact group than in the transient-exploration group. The medians show the same pattern. Thus, among users matched on PRE characteristics, repeatedly returning to particular peripheral domains is associated with a smaller decline in semantic diversity than frequently shifting between domains. This result indicates relative maintenance of diversity, rather than an absolute increase in diversity.

\subsection{Proportions of Users Forming New Core Domains}
\begin{figure}[!t]
{\setfloattype{figure}
\centering
\includegraphics[width=\columnwidth]{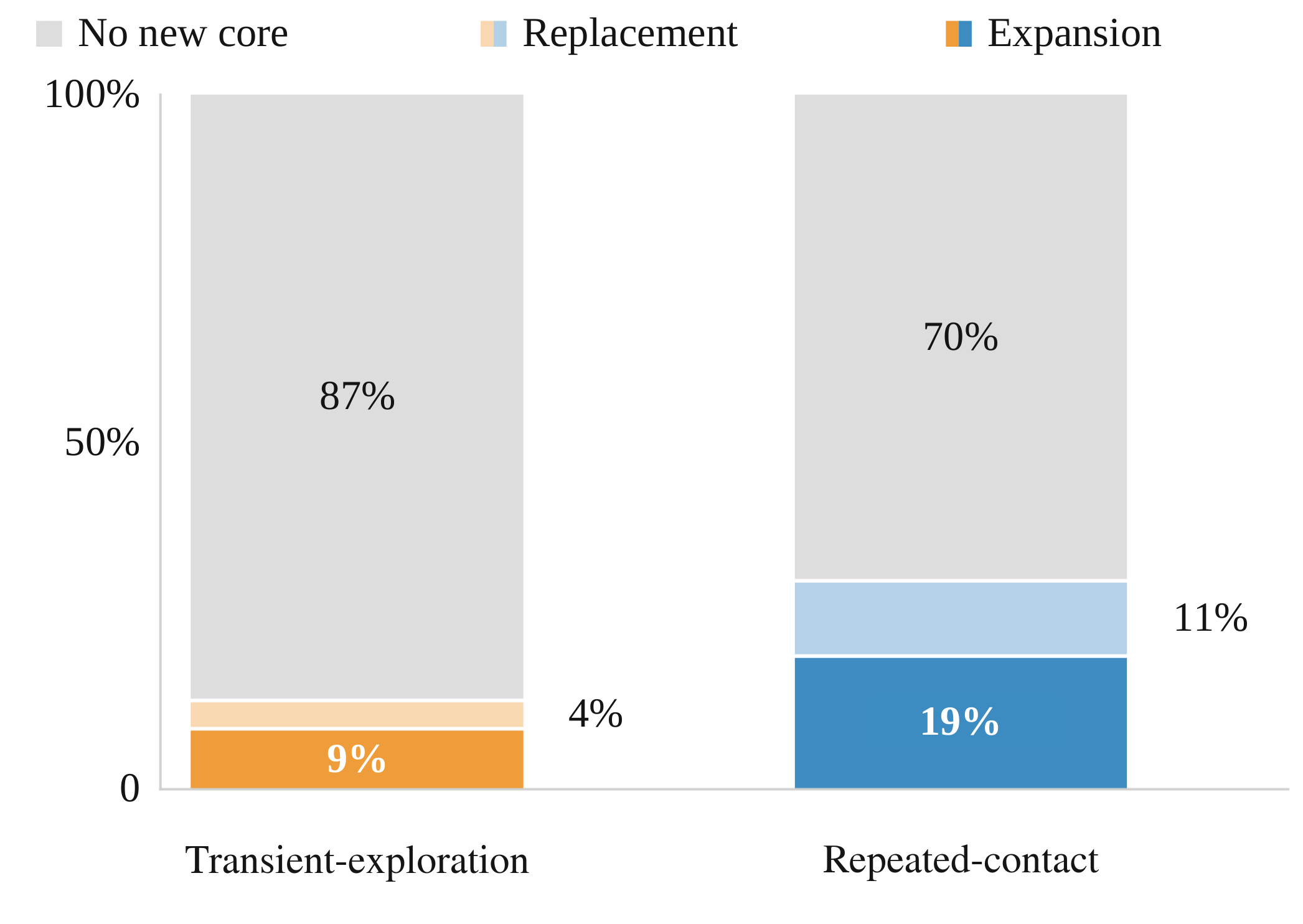}
\caption{POST core formation in the matched groups. Expansion retains all MID cores and adds a new core absent from PRE and MID; replacement adds such a core while losing at least one MID core. Percentages are rounded and use all 1,200 users in each group.}
\label{fig:newcore}
}
\end{figure}

Fig.~\ref{fig:newcore} compares new core formation in the matched groups. The repeated-contact group has a larger proportion of users who acquire new POST core domains than the transient-exploration group. In particular, expansion is more common: users retain all their MID core domains while adding domains that were not core domains in either PRE or MID. Replacement, in which new core domains are acquired while some MID core domains are lost, is also more common in the repeated-contact group. These descriptive patterns are consistent with an association between repeated peripheral contact and the acquisition of new persistent interests, including additions that preserve existing core domains.

\section{Discussion}
\subsection{Persistent Core Domains Can Coexist with Diversity}
Persistent central reading domains coexist with substantial differences in semantic diversity. Most users retain at least one core cluster across all three periods, yet GSscore varies substantially among users with similar core shares. The share of reading allocated to central domains alone therefore cannot fully describe semantic diversity.

The null-model comparisons show that observed peripheral choices contribute to greater overall semantic concentration than random peripheral choices. Reading outside core domains does not automatically provide broad semantic exposure: the particular articles selected within peripheral clusters matter as well. Understanding overall diversity requires considering how both core and peripheral articles contribute to the consumed collection, alongside the share of reading allocated to each.

\subsection{Peripheral Reading Patterns and Overall Diversity}
The repeated-contact group experiences a smaller decline in semantic diversity than the transient-exploration group. Returning to particular peripheral domains is therefore associated with relatively sustained diversity, compared with frequently changing the allocation of peripheral reading across domains. Mean GSscore nevertheless increases in both groups. The result indicates relative maintenance of diversity over the observation window, rather than an absolute improvement in the repeated-contact group.

This distinction also shows why peripheral turnover and semantic diversity should be treated as different quantities. Turnover describes changes in the monthly distribution of peripheral reading, whereas GSscore describes the semantic composition of all consumed articles. Frequent changes between peripheral domains need not correspond to a more diverse article collection over a longer period.

\subsection{New Core Formation and Expanding Interests}
A larger proportion of the repeated-contact group acquires a POST core domain that was absent from both earlier core sets. Expansion is also more common in this group, indicating that adding a new persistent reading domain can coexist with retaining existing central domains. These patterns are consistent with an association between repeated peripheral contact and a broader set of persistent interests.

The comparison is conducted at the user level. It does not establish that the particular clusters repeatedly visited in MID are the clusters that subsequently become new core domains, nor does it identify repeated contact as the cause of core formation. ``New'' is defined relative to the observed PRE and MID core sets, not to a user's entire reading history. These caveats apply when interpreting the findings as changes in persistent interests.

\subsection{Limitations}
First, matching aligns observed PRE characteristics but does not control for MID or POST reading volume. GSscore is calculated from a finite collection of article vectors, so differences in article count and composition may both contribute to its changes. Further analysis is needed to assess the contribution of subsequent reading volume. More generally, matching on three observed covariates does not remove unmeasured differences between users, and the comparisons support associations rather than causal effects.

Second, turnover and revisit rate are correlated (Fig.~\ref{fig:groups}). The group comparison therefore captures their joint pattern and cannot isolate the association of either measure with subsequent outcomes independently of the other.

Third, the findings may depend on both the core definition and the number of semantic clusters. Requiring a top-three position in at least three of four months may fail to capture all persistent domains for users who repeatedly read many clusters. Finer clusters may split articles on a topic across several domains, changing which contacts count as revisits, how much the monthly distribution appears to shift, and which domains qualify as core. Sensitivity analyses with alternative cluster counts, ranking thresholds, and persistence thresholds are needed.

Fourth, readers' opportunities to revisit a domain depend partly on how articles are presented and which topics receive continued coverage. Homepage placement, related-article links, and recommendations may bring a topic back to a reader's attention. Search, social media, newsletters, and direct visits may lead readers to different articles, while sustained coverage of an event can make more articles on the same topic available over time. The observed pattern of repeated contact may therefore reflect both readers' own interests and the opportunities they had to encounter a topic again.

Finally, the cohort consists of continuously active readers of one Japanese news service, which limits generalization to occasional readers or other news environments.

\section{Conclusion}
Using a year of Asahi Shimbun Digital browsing logs, we show that persistent core domains coexist with substantial differences in semantic diversity. Null-model comparisons that hold core articles fixed show that observed peripheral article selection is more semantically concentrated than random selection.

Among 1,200 pairs matched on PRE GSscore, article count, and core count, the repeated-contact group shows a smaller PRE-to-POST decline in semantic diversity and a higher proportion of users acquiring new POST core domains while retaining all MID core domains. Repeated peripheral contact is thus associated with the relative maintenance of diversity and expansion of persistent interests, highlighting the importance of contact continuity in addition to content breadth.

\section*{Acknowledgment}
We thank The Asahi Shimbun Company for its support. This work was supported by JST ERATO (JPMJER2502).

\end{document}